# Blinking can mimic light-induced slowing of carbon nanotubes in water

Qi Pan, Yining Gan, Steve Granick
Department of Polymer Science and Engineering, University of Massachusetts, Amherst, MA 01003, USA

**arising from** T. Kistwal et al. *Nature* **654**, 941–947 (2026); https://doi.org/10.1038/s41586-026-10632-2

The prospect of adjusting friction with light has fundamental implications for controlling both particle motion and water flow at the nanoscale. Kistwal et al.[1] report that light slows the Brownian motion of carbon nanotubes in water and ascribe this to quantum friction[2] between photo-generated excitons and water. Most of their evidence comes from fluorescence correlation spectroscopy (FCS), which infers motion from how quickly fluorescence fluctuations decay as nanotubes diffuse through a laser focus. Blinking, in which emission switches on and off, also produces such fluctuations. Here, using the authors’ published fit parameters, we construct closely similar correlation curves with power-independent diffusion; the significance is that FCS analysis cannot separate diffusion from blinking. We also show that the wide-field tracking the authors adduced as corroboration does not establish slowing.

The fitting model, Eq. 4 of ref. 1, multiplies a diffusion term with diffusion time $\tau_D$ by a photophysical factor containing a dark state fraction T, its characteristic lifetime $\tau_t$, and stretching exponent $\beta$. The published fits give T = 0.10-0.70 and $\tau_t$ = 1-9 ms, so blinking is already part of the authors’ model. However, in every comparison of responses to different power, T and $\tau_t$ are fixed at their 10 μW values, so any change of photophysics with power can appear only in $\beta$, in the apparent number of nanotubes N, or in $\tau_D$. For the DNA-wrapped nanotubes in Table ST1 of ref. 1, the fitted $\beta$ falls from 0.80 to 0.47 between 10 and 90 μW. At fixed $\tau_t$, this doubles the mean blinking relaxation time $(\tau_t/\beta)\Gamma(1/\beta)$, from 2.3 to 4.5 ms, while $\tau_D$ increases 1.7-fold. The fits therefore show the dark state changing with power, although T and $\tau_t$ were fixed on the assumption that it does not.

For the median $\beta \approx 0.7$, the stretched exponential decays over almost two decades of lag time and overlaps with the diffusion decay near $\tau_D$ (14–44 ms). To examine the sensitivity of $\tau_D$ to photophysical constraints, we generated the 10 and 90 μW curves of each series from the tabulated parameters and refitted them with $\tau_D$ fixed at a range of values (Fig. 1a, b; Extended Data Fig. 1). At each $\tau_D$, the joint fit shared $\tau_t$ between the two curves, with T, $\beta$, and N free at each power. We identified values of $\tau D$ for which the largest residual was below a numerical tolerance of 1.1% of G(0); this number lies within the range of change in $G(\tau)$, 0.1–1.5% of G(0), that ref. 1 reports. In all nine series where $\tau_D$ rises by more than a third, a single $\tau_D$ describes both reconstructed curves within this tolerance, for all waist ratios implied by ref. 1 (Extended Data Table 1b). The rise in $\tau_D$ therefore reflects the choice to hold T and $\tau_t$ fixed.

Over the fourteen power series, the change in $\tau_D$ correlates with the change in $\beta$ (Spearman $\rho = -0.83$, $P < 0.001$; $\rho = -0.73$, $P = 0.02$ without the controls; Fig. 1c). The four series that do not slow (nitro-aryl $sp^3$ defects, $D_2O$, 80% glycerol, and dense guanine defects) are ref. 1’s mechanistic controls. In these, $\beta$ changes by 0.05 or less and the mean count rate (N times the tabulated brightness) rises just 2.0- to 3.9-fold over the nine-fold range of power, compared to 7.5- to 12.5-fold in the four series that slow most (Extended Data Table 1a). If emission measures exciton population, as ref. 1 assumes for its analyte experiments, the controls barely change it, so they cannot test whether localization or the solvent suppresses friction.

Any hydrodynamic time should scale with solvent viscosity but the fitted values of $\tau_D$ do not. At 10 µW it is ~14 ms in water and ~15 ms in 20% glycerol, whose viscosity is nearly twice that of water[3]. In 80% glycerol, about 50 times more viscous than water if Ref. 1 referred to wt-%, $\tau_D$ is 43 ms, whereas viscosity scaling would give about 0.7 s. In $D_2O$, only ~25% more viscous than water at the experimental temperature, $\tau_D$ is 30 ms. Because $\tau_D$ in these solvents does not scale with viscosity, its insensitivity to power is not evidence that they suppress friction.

Riboflavin quenches emission about fourfold (Fig. 2a of ref. 1) and at 20 µW it raises D to 2.98 $\mu m^2\ s^{-1}$ (Supplementary Table 7 of ref. 1). In ref. 1’s model, excitons can only slow the nanotubes; however, no matter how many excitons are removed, D cannot exceed its zero-power value of 1.7 $\mu m^2\ s^{-1}$ (Fig. 1c of ref. 1). The riboflavin value is 75% higher.

At fixed concentration, N increases 1.5- to 3.5-fold with power in every series, controls included. Ref. 1 attributes the increase to the low quantum yield of nanotubes, which does not change how many nanotubes are in the focus.

Wide-field tracking needs no model of emission and therefore should settle the question. Ref. 1 compares 200 and 300 mW in four experiments, each with “more than five” tracked particles, and report no uncertainty for the fitted D or for the exponent $\alpha$ of the mean-squared displacement (MSD). The deposited videos last 14.4 s, so each analyzed trajectory spans the whole recording, and the MSDs extend to 10 s, where few independent displacements contribute per trajectory. In the 2.3 µm sample slit, every nanotube is within about a micrometer of a wall, so selecting nanotubes that stay in focus for 14.4 s may favor observing tubes that interact with the walls.

The tracking and FCS results also disagree. Raising the wide-field intensity 1.5-fold lowers the tracked D of deoxycholate-coated nanotubes by 31%, from 0.75 to 0.52 $\mu m^2\ s^{-1}$. In FCS of the same nanotubes, the same 1.5-fold step, 60 to 90 µW, lowers D by only 17% (Supplementary Table 9 of ref. 1). The wide-field intensity, 100 W $cm^{-2}$, is at least ~30 to 200 times lower than in FCS (5-32 kW $cm^{-2}$, depending on the focal waist (Extended Data Table 1b), and the absorbance at 561 nm is less than twice that at 485 nm (Extended Data Fig. 1a of ref. 1). The tracked tubes would thus respond nearly twice as strongly to at least ten times fewer absorbed photons. The power $\alpha$ also falls, from 1.02 to 0.92. If this decrease is significant, it cannot be explained solely by a change in a constant Brownian diffusion coefficient, and the prefactors with units of $\mu m^2\ s^{-\alpha}$, cannot be compared as ordinary diffusion coefficients. Transient adhesion to the walls could lower both the MSD and $\alpha$.

The reversibility of the reported effect (Supplementary Fig. 7b of ref. 1) does not distinguish it from blinking, which also is reversible. The Atto 488 control tests the optical system but does not test nanotube photophysics. Dual-focus FCS[4] or FCS at several focal sizes[5] with excitation-dependent photophysics controlled could distinguish diffusion from blinking, because a diffusion time scales with the square of the length scale and a photophysical time does not. In tracking experiments on deoxycholate-coated nanotubes at 561 nm, from 0.25 to 5.09 kW $cm^{-2}$, which is at least ~1.7 to 30 times the intensity used in ref. 1, we find no statistically significant dependence of diffusion on intensity over the measured range[6]. We do not discuss here the terahertz spectra or simulations of ref. 1 as they concern the mechanism.

**Data availability.** No new data were generated in this study. The data are taken from ref. 1.

**Contributions.** Q.P., Y.G., and S.G. devised and wrote the manuscript.

**Correspondence** to Steve Granick.

**Competing interests.** The authors declare no competing interests.

**Acknowledgements.** Supported by grant DE-SC0025024 funded by the U.S. Department of Energy Office of Basic Energy Sciences.

**<u>Figure 1</u>. Reconstructed correlation curves are consistent with unchanged diffusion. (a)** Reconstructed correlation curves of $(GT)_{10}$ nanotubes at 10 μW (orange) and 90 μW (blue), normalized to their zero-lag amplitudes G(0). Thick lines, curves generated from ref. 1’s fit parameters; dashed lines: fits with one $τ_D$ (28.57 ms, grey dotted line) and one $τ_t$ for both powers, with T, β and N free for each. Lower panel: residuals of the dashed fits as a percent of G(0); grey band, numerical tolerance, 1.1% of G(0). **(b)** Ranges of $τ_D$, relative to ref. 1’s 10 μW value, that fit the curves within the numerical tolerance, for the nine series for which ref. 1 reports increases by more than a third. Light bars, 10 μW curve alone ($τ_t$, T, β and N free, as in ref. 1). Dark bars, both curves with $τ_D$ and $τ_t$ shared. These ranges describe sensitivity to the numerical tolerance, not statistical confidence intervals. Open and filled circles, $τ_D$ reported in ref. 1 at 10 and 90 μW. In every series, the 10 μW curve is fitted within this tolerance by the $τ_D$ that ref. 1 reports at 90 μW. **(c)** Percentage change in $τ_D$ between 10 and 90 μW, plotted against the change in β (Extended Data Table 1). Orange, ref. 1’s mechanistic controls (nitro-aryl defects, $D_2O$, 80% glycerol, and dense guanine defects); grey, medium guanine-defect density, for which the reported $τ_D$ increases by 24% with $Δβ = −0.03$; blue, all other series. Spearman $ρ = −0.83$ ($n = 14$, $P < 0.001$); without the controls, $ρ = −0.73$ ($n = 10$, $P = 0.02$). All fits: axial-to-lateral waist ratio 10

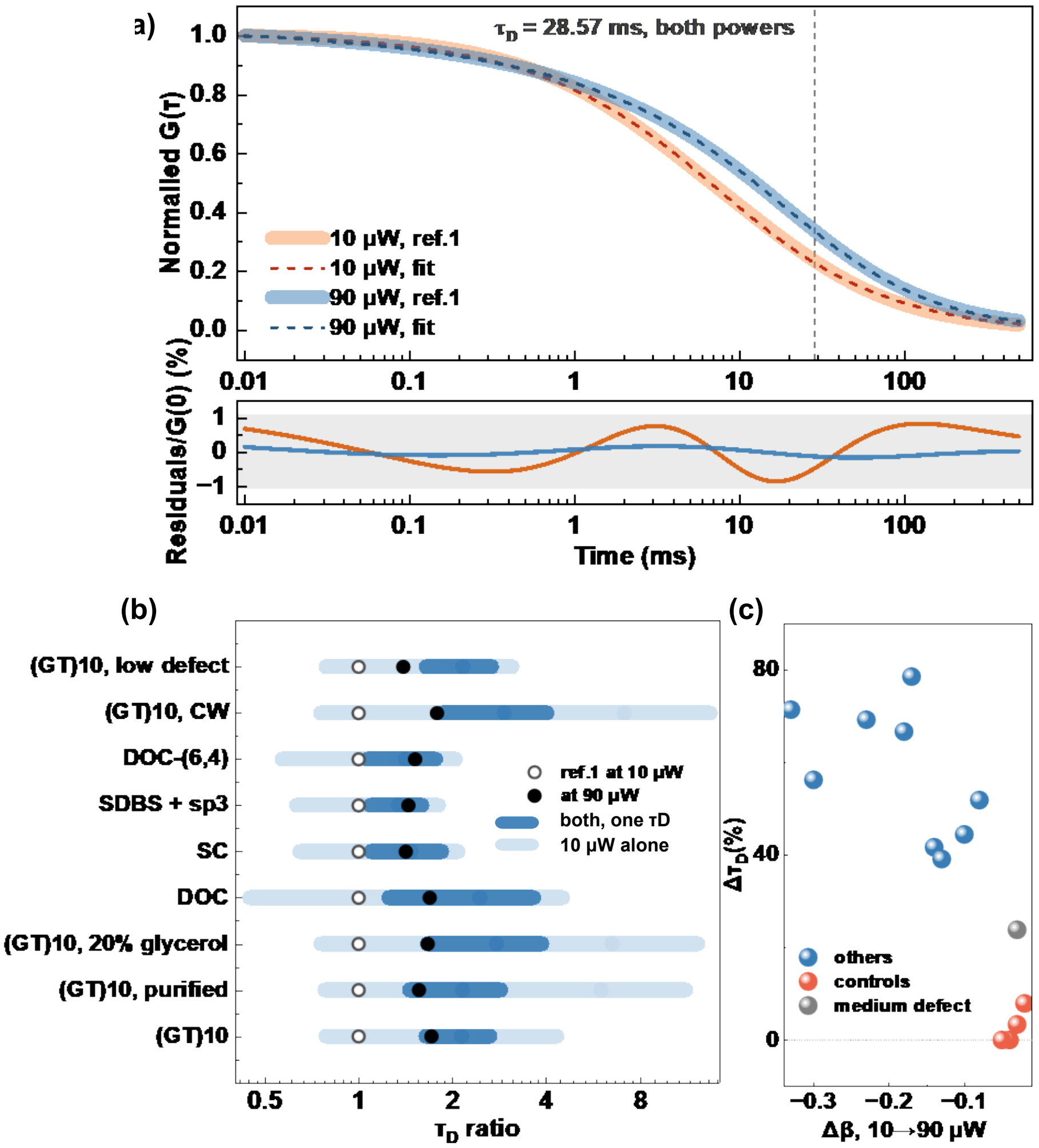

**Extended Data Fig. 1. Refits of the nine series in which ref. 1 reports that $\tau_D$ rises by more than a third.** For each series (ref. 1 table and reported rise in the title), **top panel**: correlation curves at 10 µW (light grey) and 90 µW (dark grey), normalized to G(0). Thick lines, curves generated from ref. 1’s fit parameters; dashed lines, joint fits with one $\tau_D$ (dotted line; value and largest residual in panel) and one $\tau_t$ for both powers, with T, β and N free for each curve. **Middle panel**: largest absolute residual, as a percentage of G(0), with $\tau_D$ held at multiples of ref. 1’s 10 µW value and the other parameters refitted. Light blue, 10 µW curve alone ($\tau_t$, T, β and N free, as in ref. 1); dark blue, both curves with $\tau_D$ and $\tau_t$ shared. Solid lines, axial-to-lateral waist ratio 10. The axial-to-lateral waist ratio (or structure parameter) is not critical here, since at both values (1.1 and 10), the 10 and 90 µW curves can be fitted with a single shared τD, and a waist ratio < 2.5 is outside the typical range for one-photon confocal FCS. Grey band, numerical tolerance, 1.1% of G(0). **Bottom panel**: $\tau_D$ values within the threshold at waist ratio 10, as summarized in Fig. 1b; open and filled circles, $\tau_D$ reported in ref. 1 at 10 and 90 µW. Fitted parameters are in Supplementary Table 1.

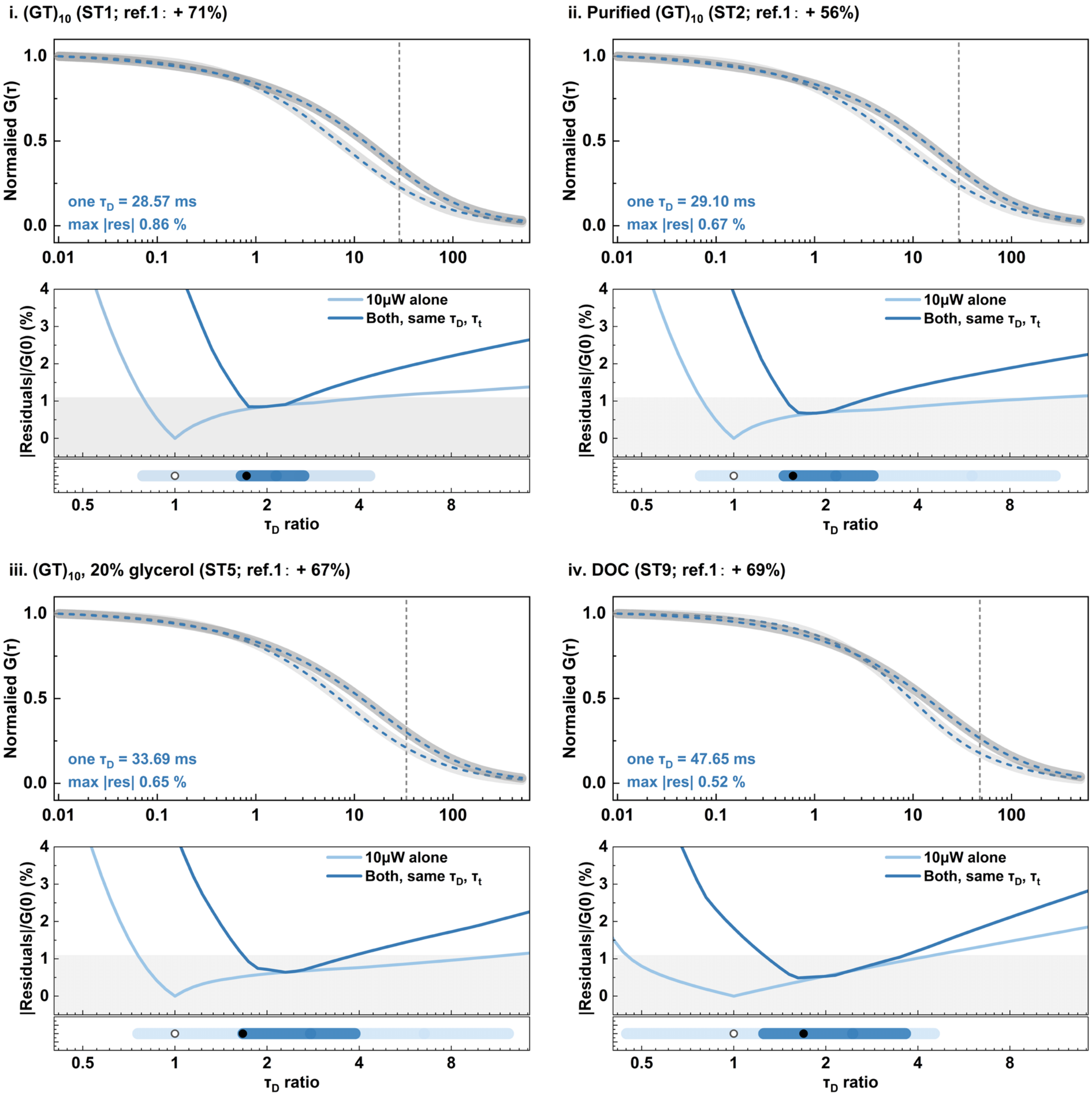

i. $(GT)_{10}$ (ST1; ref.1: + 71%)
Normalied G(τ)
1.0
0.5
0.0
one $τ_D$ = 28.57 ms
max |res| 0.86 %
0.01 0.1 1 10 100
|Residuals|/G(0) (%)
4
3
2
1
0
10μW alone
Both, same $τ_D$, $τ_t$
0.5 1 2 4 8
$τ_D$ ratio
ii. Purified $(GT)_{10}$ (ST2; ref.1: + 56%)
Normalied G(τ)
1.0
0.5
0.0
one $τ_D$ = 29.10 ms
max |res| 0.67 %
0.01 0.1 1 10 100
|Residuals|/G(0) (%)
4
3
2
1
0
10μW alone
Both, same $τ_D$, $τ_t$
0.5 1 2 4 8
$τ_D$ ratio
iii. $(GT)_{10}$, 20% glycerol (ST5; ref.1: + 67%)
Normalied G(τ)
1.0
0.5
0.0
one $τ_D$ = 33.69 ms
max |res| 0.65 %
0.01 0.1 1 10 100
|Residuals|/G(0) (%)
4
3
2
1
0
10μW alone
Both, same $τ_D$, $τ_t$
0.5 1 2 4 8
$τ_D$ ratio
iv. DOC (ST9; ref.1: + 69%)
Normalied G(τ)
1.0
0.5
0.0
one $τ_D$ = 47.65 ms
max |res| 0.52 %
0.01 0.1 1 10 100
|Residuals|/G(0) (%)
4
3
2
1
0
10μW alone
Both, same $τ_D$, $τ_t$
0.5 1 2 4 8
$τ_D$ ratio

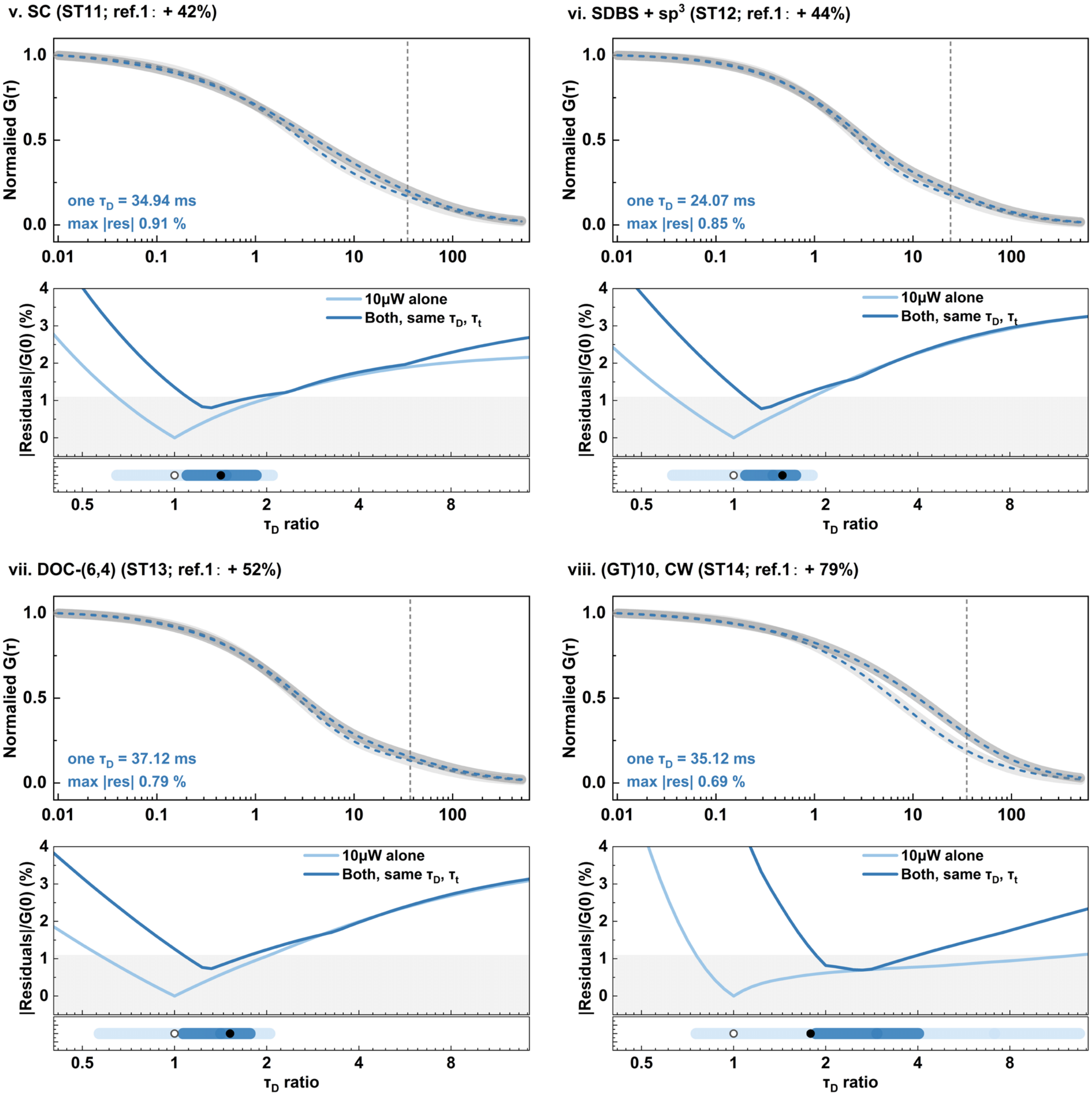

v. SC (ST11; ref.1: + 42%)
Normalied G(τ)
1.0
0.5
0.0
one $τ_D$ = 34.94 ms
max |res| 0.91 %
0.01 0.1 1 10 100
|Residuals|/G(0) (%)
4
3
2
1
0
10μW alone
Both, same $τ_D$, $τ_t$
0.5 1 2 4 8
$τ_D$ ratio
vi. SDBS + $sp^3$ (ST12; ref.1: + 44%)
Normalied G(τ)
1.0
0.5
0.0
one $τ_D$ = 24.07 ms
max |res| 0.85 %
0.01 0.1 1 10 100
|Residuals|/G(0) (%)
4
3
2
1
0
10μW alone
Both, same $τ_D$, $τ_t$
0.5 1 2 4 8
$τ_D$ ratio
vii. DOC-(6,4) (ST13; ref.1: + 52%)
Normalied G(τ)
1.0
0.5
0.0
one $τ_D$ = 37.12 ms
max |res| 0.79 %
0.01 0.1 1 10 100
|Residuals|/G(0) (%)
4
3
2
1
0
10μW alone
Both, same $τ_D$, $τ_t$
0.5 1 2 4 8
$τ_D$ ratio
viii. (GT)10, CW (ST14; ref.1: + 79%)
Normalied G(τ)
1.0
0.5
0.0
one $τ_D$ = 35.12 ms
max |res| 0.69 %
0.01 0.1 1 10 100
|Residuals|/G(0) (%)
4
3
2
1
0
10μW alone
Both, same $τ_D$, $τ_t$
0.5 1 2 4 8
$τ_D$ ratio

**ix. (GT)10, low defect (ST15; ref.1: + 39%)**

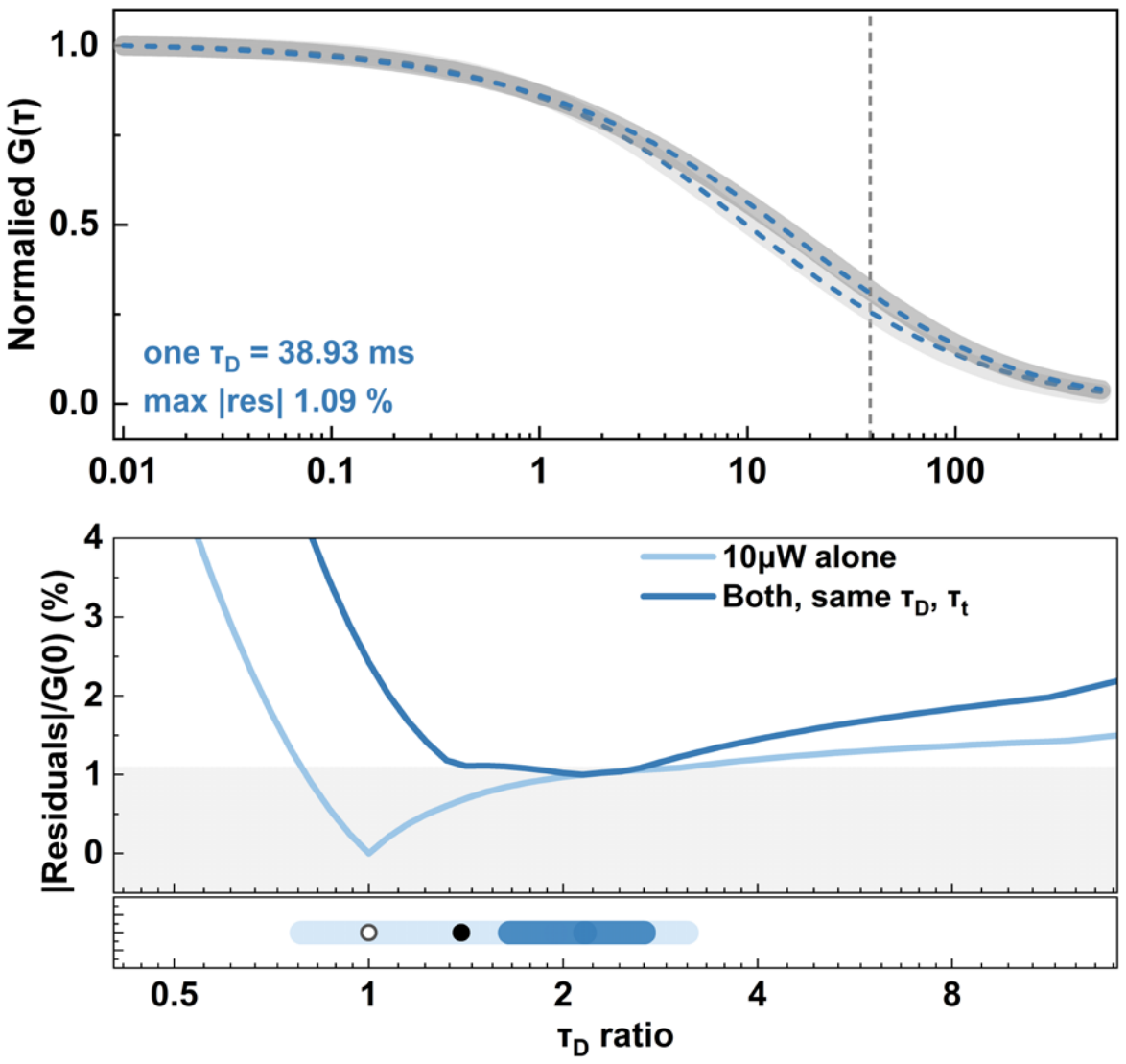

**Extended Data Table 1. Published fit values and focal geometry of ref. 1. (a)** The fourteen excitation-power series, from Supplementary Tables 1–5 and 9–15 of ref. 1 without refitting, ordered by the reported change in $\tau_D$. $\Delta\tau_D = \tau D(90\ \mu W)/\tau_D(10\ \mu W) - 1$; $\Delta\beta = \beta\ (90\ \mu W) – \beta\ (10\ \mu W)$. In ref. 1, T and $\tau_t$ are fixed at their 10 µW values. Count-rate ratio, N × brightness at 90 µW divided by the same product at 10 µW; this is the ratio of mean count rates if brightness is the count rate per particle. [a] Series used in ref. 1 as mechanistic controls. (**b)** Focal geometry implied by ref. 1’s statements. Effective volume $V = \pi^{3/2}\ w_{xy}^2\ w_z$ with $1/e^2$ radii; mean intensity $P/(\pi\ w_{xy}^2)$. The dye calibration (Atto 488, $D = 400\ \mu m^2\ s^{-1}$, $\tau_D = 0.24$ ms) with the stated volume gives a waist ratio of 1.1, which is implausible for a confocal volume; such volumes are elongated along the optical axis, typically three- to sixfold. The nanotube $\tau_D$ and D values with the same volume of 1.5 fL give 6.9–10. The simulation in ref. 1’s Supplementary Information Fig. 23 uses a third geometry. The D values in ref. 1 require $w_{xy}$ = 0.30–0.34 µm. Using the dye-calibrated 0.62 µm they would be 3.3 to 4.3 times larger.

**a | Published fit values for the fourteen excitation-power series of ref. 1**

| Series | Table | $\tau_D$ 10 (ms) | $\tau_D$ 90 (ms) | $\Delta\tau_D$ (%) | $\beta$ 10 | $\beta$ 90 | $\Delta\beta$ | T | $\tau_t$ (ms) | N 10 | N 90 | Count-rate ratio 90/10 |
|---|---|---|---|---|---|---|---|---|---|---|---|---|
| $(GT)_{10}$, CW | ST14 | 14 | 25 | +79 | 0.70 | 0.53 | −0.17 | 0.31 | 2.0 | 2.0 | 7.0 | 10.9 |
| $(GT)_{10}$ | ST1 | 14 | 24 | +71 | 0.80 | 0.47 | −0.33 | 0.28 | 2.0 | 3.0 | 9.3 | 12.3 |
| DOC | ST9 | 26 | 44 | +69 | 0.74 | 0.51 | −0.23 | 0.50 | 9.0 | 1.8 | 5.0 | 12.5 |
| $(GT)_{10}$, 20% glycerol | ST5 | 15 | 25 | +67 | 0.70 | 0.52 | −0.18 | 0.30 | 2.2 | 4.0 | 7.1 | 7.5 |
| Purified $(GT)_{10}$ | ST2 | 16 | 25 | +56 | 0.72 | 0.42 | −0.30 | 0.30 | 2.0 | 1.6 | 4.0 | 5.8 |
| DOC-(6,4) | ST13 | 27 | 41 | +52 | 0.77 | 0.69 | −0.08 | 0.70 | 2.5 | 1.0 | 3.5 | 9.0 |
| SDBS + sp3 | ST12 | 18 | 26 | +44 | 0.86 | 0.76 | −0.10 | 0.60 | 2.3 | 3.0 | 6.0 | 3.5 |
| SC | ST11 | 24 | 34 | +42 | 0.68 | 0.54 | −0.14 | 0.60 | 2.0 | 2.5 | 6.0 | 5.1 |
| $(GT)_{10}$, low guanine defect | ST15 | 23 | 32 | +39 | 0.80 | 0.67 | −0.13 | 0.30 | 3.0 | 2.0 | 5.0 | 7.7 |
| $(GT)_{10}$, medium guanine defect | ST15 | 21 | 26 | +24 | 0.72 | 0.69 | −0.03 | 0.50 | 3.7 | 1.9 | 3.6 | 3.5 |
| DOC + nitro-aryl $sp^3$ [a] | ST10 | 19 | 20.5 | +8 | 0.80 | 0.78 | −0.02 | 0.30 | 4.0 | 2.3 | 4.5 | 2.8 |
| $(GT)_{10}$, D2O [a] | ST3 | 30 | 31 | +3 | 0.60 | 0.57 | −0.03 | 0.20 | 1.0 | 1.5 | 3.1 | 3.9 |
| $(GT)_{10}$, high guanine defect [a] | ST15 | 22 | 22 | 0 | 0.70 | 0.65 | −0.05 | 0.60 | 3.2 | 2.2 | 4.0 | 2.0 |
| $(GT)_{10}$, 80% glycerol [a] | ST4 | 43 | 43 | 0 | 0.86 | 0.82 | −0.04 | 0.10 | 1.0 | 2.0 | 3.0 | 2.2 |

**b | Focal geometry implied by ref. 1**

| | From dye calibration | From stated volume and nanotube τD, D | SI simulation (Fig. S23) | Stated in ref. 1 |
|---|---|---|---|---|
| Lateral waist $w_{xy}$ (µm) | 0.62 | 0.30–0.34 | 0.48 | not stated |
| Axial waist $w_z$ (µm) | 0.70 | 2.33–2.99 | 2.21 | not stated |
| Waist ratio $w_z/w_{xy}$ | 1.1 | 6.9–10 | 4.6 | not stated |
| Effective volume (fl) | 1.5 | 1.5 | 2.8 | 1.5 |
| Atto 488 $\tau_D$ (ms) | 0.24 | 0.056–0.072 | 0.14 | 0.24 |
| Mean intensity at 60 / 90 µW (kW-$cm^{-2}$) | 5.0 / 7.5 | 16.5–21 / 25–32 | 8.3 / 12.4 | not stated |

**Supplementary Table 1. Parameters of the constant-$\tau_D$ joint fits.*** For each of the nine series in Extended Data Fig. 1, the 10 and 90 µW curves were fitted jointly with one $\tau_D$ and one $\tau_t$, and with T, β and N free for each curve. Largest residual as a percentage of G(0). Upper block, axial-to-lateral waist ratio 10. Times in ms.

* The diffusion time $\tau_D$ was selected to minimize the sum of squared residuals (performed using the MATLAB function Isqnonlin, a nonlinear least-squares solver). To avoid the curve with the larger G(0) weighing more in this joint fit, each curve was normalized before fitting. The fitted N was then converted back to absolute units as $N = N_{fit} / G(0)$. Fits performed independently in MATLAB (lsqnonlin) and Origin (global fit) gave consistent results.

| Series | $\tau_D$ | $\tau_t$ | T 10 | β 10 | N 10 | T 90 | β 90 | N 90 | $\lvert$Max res.$\rvert$/G(0) (%) |
| --- | --- | --- | --- | --- | --- | --- | --- | --- | --- |
| $(GT)_{10}$, CW | 35.12 | 6.52 | 0.67 | 0.59 | 4.09 | 0.49 | 0.45 | 9.44 | 0.69 |
| $(GT)_{10}$ | 28.57 | 5.67 | 0.58 | 0.64 | 5.08 | 0.40 | 0.41 | 11.09 | 0.86 |
| DOC | 47.65 | 10.86 | 0.68 | 0.73 | 2.80 | 0.54 | 0.50 | 5.46 | 0.52 |
| $(GT)_{10}$, 20% glycerol | 33.69 | 6.82 | 0.63 | 0.60 | 7.50 | 0.47 | 0.45 | 9.28 | 0.65 |
| Purified $(GT)_{10}$ | 29.10 | 5.53 | 0.56 | 0.59 | 2.50 | 0.41 | 0.38 | 4.71 | 0.67 |
| DOC-(6,4) | 37.12 | 2.59 | 0.74 | 0.76 | 1.14 | 0.69 | 0.69 | 3.45 | 0.79 |
| SDBS + $sp^3$ | 24.07 | 2.41 | 0.65 | 0.84 | 3.42 | 0.60 | 0.75 | 5.95 | 0.85 |
| SC | 34.94 | 2.34 | 0.67 | 0.65 | 3.01 | 0.62 | 0.52 | 6.36 | 0.91 |
| $(GT)_{10}$, low defect | 38.93 | 6.22 | 0.50 | 0.68 | 2.80 | 0.41 | 0.55 | 5.92 | 1.09 |